\documentclass{vgtc}                          

\graphicspath{{figures/}{pictures/}{images/}{./}} 

\usepackage{times}                     
\usepackage{tabu}                      
\usepackage{booktabs}                  
\usepackage{mathptmx}                  
\usepackage{amsmath}                   
\usepackage{float}
\usepackage{xcolor}
\usepackage{enumitem}

\onlineid{0}
\vgtccategory{Research}
\vgtcinsertpkg

\title{Integrating Agentic AI and Spatial Computing for Adaptive Neurodevelopmental VR Therapy}

\author{Francisco Javier Postigo-Capellán\\ %
       \scriptsize Department of Computer Science and AI \\ \scriptsize University of Córdoba  %
\and José Manuel Alcalde-Llergo\\ %
    \scriptsize Department of Computer Science and AI \\ \scriptsize University of Córdoba %
\and Araceli Sánchez-Raya\\ %
    \scriptsize Department of Psychology \\ \scriptsize University of Córdoba %
\and Carolina Pérez-Dueñas\\ %
    \scriptsize Department of Psychology \\ \scriptsize University of Córdoba %
\and Enrique Yeguas-Bolívar\thanks{e-mail: eyeguas@uco.es}\\ %
    \scriptsize Department of Computer Science and AI \\ \scriptsize University of Córdoba}

\teaser{

 \centering
 \includegraphics[width=0.75\textwidth]{AIFlow.pdf}
 \caption{Agentic AI pipeline for adaptive spatial guidance. (a) The user initiates the cycle via a verbal request. (b) An exocentric virtual camera network captures real-time 2D frames of the dynamic environment. (c) The pipeline processes the query alongside the visual data using a VLM. (d) The generated response is delivered through 3D spatial audio to guide the patient.}
 \label{fig:ai_architecture}
}

\abstract{
    Virtual Reality (VR) provides a highly controlled, secure environment for training Activities of Daily Living (ADLs) in children diagnosed with neurodevelopmental disorders. Traditional clinical interventions often struggle with the generalization gap, where skills acquired in a sterile clinical setting fail to transfer to the real world due to a lack of embodied engagement, contextual similarity, and spatial depth. Current standalone VR solutions face a severe software engineering limitation: reliance on rigid, deterministic state machines. These static architectures lack dynamic adaptability, frequently causing cognitive blocks when users deviate from expected paths. This paper presents the design of a modular VR platform that implements evidence-based clinical practices to guide pediatric patients through therapeutic minigames. To overcome deterministic limitations, we embed an Agentic AI assistant. By utilizing a network of exocentric virtual cameras, the system bypasses standard LLM spatial hallucinations; it analyzes real-time frames during user blocks to deliver accurate, context-aware spatial guidance via 3D audio. This architecture bridges embodied therapeutic mechanics with agentic perception, providing a failure-tolerant tool designed to maximize patient autonomy, reduce anxiety, and ensure continuous therapeutic adherence.
} 


\begin{document}

\firstsection{Introduction}
\maketitle

When a neurodevelopmental disorder, such as Autism Spectrum Disorder (ASD) or Attention Deficit Hyperactivity Disorder (ADHD), is diagnosed, 
specialized clinical, psychological, and educational support is required to facilitate the acquisition of ADLs.
While traditional clinical therapies, such as Applied Behavior Analysis (ABA) or the TEACCH method, are foundational, they consistently struggle with the phenomenon known as the generalization gap \cite{Odom2003}. Skills acquired in the isolated environment of a consultation room, or through 2D tablet applications, frequently fail to transfer effectively to the patient's daily routines at home or school due to a critical lack of physical similarity, haptic feedback, and spatial depth. 

The convergence of clinical psychology and spatial computing has positioned VR as an effective tool to bridge this generalization gap \cite{DelgadoReyes2020}. Grounded in the 3E Cognitive approach (Embodied, Enacted, Environmentally structured) \cite{Fridhi2020}, VR forces real motor gestures and spatial reasoning, such as reaching and grasping, while entirely eliminating real-world physical risks, such as handling glass, operating electrical devices, or interacting with fire.


Despite the proven clinical efficacy of gamified VR in digital therapeutics \cite{Silva2026}, modern immersive applications face a critical software engineering limitation: systemic procedural rigidity. If a pediatric patient displaces an object outside the expected interaction colliders or forgets a specific micro-step in a complex sequence, traditional state-machine-driven software cannot dynamically assist them 
This rigid algorithmic nature induces deep frustration, breaks the therapeutic immersion, and can trigger the very behavioral crises the therapy aims to prevent. 

This paper tackles this limitation by detailing the comprehensive software engineering of a low-stimulation VR household optimized for mobile headsets, and integrating an Agentic AI powered by Visual Language Models (VLMs). 

The main contributions of this work are:

i) The design and implementation of a failure-tolerant, low-stimulation VR environment tailored for pediatric neurodevelopmental therapy, grounded in the 3E Cognitive approach.

ii) A novel exocentric virtual camera pipeline that grants VLMs real-time spatial perception, effectively eliminating the spatial hallucination problem inherent in text-based models.

iii) An adaptive, visual agentic co-therapist architecture providing context-aware, 3D auditory guidance when patients deviate from expected operational paths.

\section{Background and Related Work}
The design of our platform is driven by the principles of cognitive rehabilitation and the strict architectural constraints of modern standalone spatial computing.

\subsection{VR in Cognitive Rehabilitation and Digital Therapeutics}

VR-based cognitive rehabilitation (VR-CR) utilizes highly structured environments to filter out irrelevant interactive noise, effectively mitigating the sensory overstimulation common in neurodevelopmental disorders \cite{Bashiri2017}.  The physical world is inherently multisensory, unpredictable, and dynamic, which frequently saturates the perceptive processing of children with neurodevelopmental disorders. This allows developers to strictly control the cognitive load, training executive functions and motor skills in a space perceived as safe and predictable by the child \cite{Bashiri2017}.

The rise of digital therapeutics has established successful models in this domain \cite{Silva2026}. For instance, \textit{EndeavorRx} became the first FDA-approved video game for ADHD: by forcing simultaneous multitasking, it directly stimulates neural networks associated with selective attention and inhibitory control \cite{Babu2025}. In the immersive 3D space, platforms like \textit{Floreo} have demonstrated the viability of teaching social skills and community routines to neurodiverse individuals via supervised VR sessions \cite{FloreoWeb}. Our platform hybridizes these approaches, combining the immediate, positive reward mechanics of \textit{EndeavorRx} with the practical, embodied spatial training of complex daily routines seen in \textit{Floreo} \cite{Chen2024}.

\subsection{Technological Constraints of Spatial Computing}

Developing therapeutic applications for modern mobile standalone headsets, specifically those powered by mobile architectures like Meta Quest 
, imposes severe computational and ergonomic constraints. Maintaining a high, stable frame rate (a strict minimum of 72 fps) is not merely a technical goal, but a fundamental medical requirement to prevent cybersickness (vestibulo-ocular discrepancy) and cervical fatigue in pediatric populations 
\cite{Fong2026}.This hardware limitation dictates specific architectural decisions regarding graphic rendering pipelines, leading to our adoption of a mobile-optimized rendering pipeline compatible with the OpenXR standard. These technologies ensure a decoupled, scalable architecture capable of supporting our procedural design and the integration of agentic AI while guaranteeing absolute patient safety.

\section{Design: Core Architecture and Clinical Adaptations}
The therapeutic platform was engineered using a modular architecture based on a real-time 3D engine with a forward rendering pipeline. The primary objective of the structural design was to translate abstract clinical requirements, specifically the avoidance of cognitive saturation, into tangible, robust software engineering decisions.{Specifically, this platform is tailored for pediatric users (ages 10 to 17) with neurodevelopmental disorders from the Early Childhood Intervention Center (CAIT) of the University of Cordoba, requiring only that they can tolerate wearable headsets.}

\subsection{Absolute Mitigation of Sensory Overstimulation}
A primary and pervasive symptom in many neurodevelopmental disorders, particularly within ASD, is sensory hyper-reactivity. Individuals often struggle to filter out background details, leading to rapid cognitive exhaustion. To satisfy the clinical requirement of avoiding visual and cognitive overstimulation, a strict low-poly art direction was adopted for the entire virtual household. High-density polygonal meshes and photorealistic textures, which inherently introduce visual noise and unnecessary detail, were avoided in favor of flat, easily identifiable colors and homogeneous surfaces. This design choice ensures that only the therapeutically relevant objects stand out, naturally guiding the patient's visual attention.

Furthermore, to liberate the GPU and prevent thermal throttling on the standalone Meta Quest headsets, real-time dynamic shadows and complex shader calculations were eliminated. Instead, static illumination was pre-calculated and baked directly into the textures (baked lighting). This optimization strategy significantly reduces draw calls, ensuring peak performance (locked at 72 fps) and providing a calm, visually clean aesthetic. Auditory stimuli are similarly controlled; the environment lacks sudden, unpredictable background noises, relying instead on soft, spatialized audio cues that serve exclusively to confirm user actions and provide positive reinforcement.

\subsection{Ergonomic Interaction and World Space UI}
Standard 2D interfaces attached directly to the user's camera view (screen space UI) break immersion and are a known trigger for nausea in VR. Consequently, the system employs world space UI: floating canvas panels anchored physically within the 3D room. Instructions are deliberately concise, highly direct, and utilize a large, readable typography. The user controls the reading pace by pressing a button to advance the text, granting them absolute control over the assimilation of instructions and eliminating time-based anxiety.

Interaction is driven by the OpenXR standard. To further reduce cognitive load and prevent the user from interacting with irrelevant background decor, the system employs logical physics layer filtering. This restricts physics calculations exclusively to designated therapeutic objects. 

A vital clinical feature is the integration of a restorative emergency mechanic bound to the player controller. If the environment enters an unrecoverable state or the patient becomes frustrated, this triggers a confirmation panel that, upon acceptance, restores all dynamic objects to their original spatial coordinates, allowing for safe task repetition.

To prevent cybersickness, continuous artificial locomotion (smooth turning and joystick walking) is disabled. Movement is limited to parabolic raycast teleportation onto clearly designated, valid areas defined by a runtime navigation mesh system (e.g., specific rugs). Finally, by utilizing oversized spherical colliders and triggers in the physics engine, the system intentionally relaxes the strict psychomotor precision usually required by commercial VR hardware. This high-tolerance paradigm accommodates patients with fine motor deficits or dyspraxia, keeping their focus entirely on the cognitive sequence of the training rather than on raw physical dexterity.

\section{Methodology: Clinical Implementation of ADL Modules}
The operational core of the platform consists of an itinerary of structured, modular minigames. Following the clinical principles of task analysis, complex ADLs are fragmented into unidirectional, sequential micro-objectives. This methodology avoids cognitive dispersion by forcing the user to focus on a single interactive stimulus at a time; subsequent rooms remain locked until the current therapeutic objective is met. The system relies heavily on continuous positive validation: every correct action triggers an immediate auditory victory sound and visual feedback, reinforcing learning and behavioral adaptation through operant conditioning.

\textbf{Phase 0: AI Scaffolding and Agency.} Before the primary ADL modules, the user completes a brief scaffolding tutorial designed to introduce the Agentic AI. In this phase, the child is explicitly taught that the virtual co-therapist is available and is instructed on how to proactively ask for help using natural language.

\begin{figure}[htbp]
 \centering
 \includegraphics[width=\columnwidth]{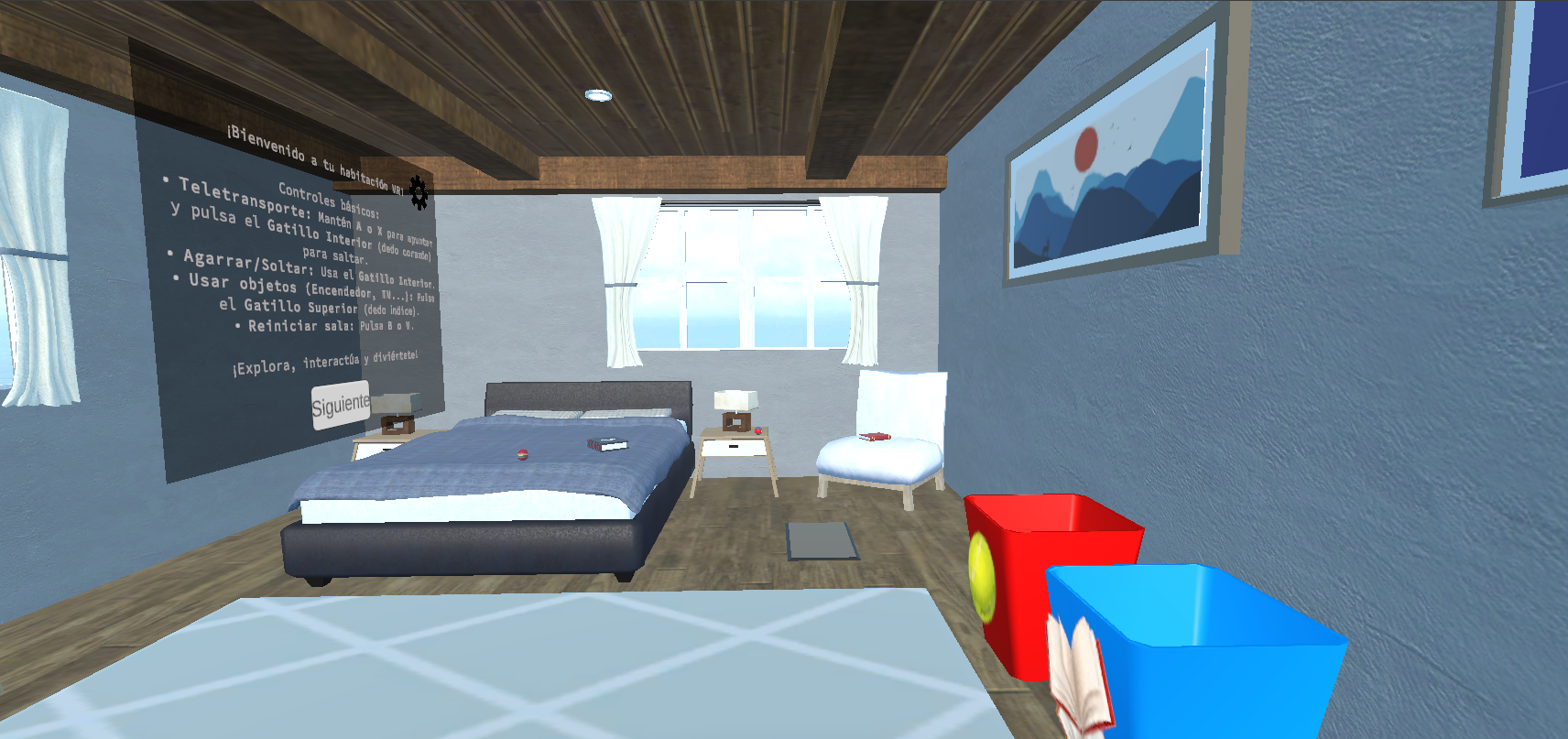}
 \caption{Controlled bedroom environment for Phase 1.}
 \label{fig:bedroom}
\end{figure}

\textbf{Phase 1: Categorization and Error Recovery.} The experience initiates in a controlled bedroom environment.  {Following the AI introduction,} the user faces a primary categorization problem: sorting scattered objects into their corresponding colored bins {(see Fig.~\ref{fig:bedroom})}.

This phase introduces the system's fail-safe error recovery mechanism. If the user makes an incorrect placement, the system reproduces a soft error sound and instantly zeroes out the object's physical velocity vectors (both linear and angular) and restores it to its original matrix coordinates. This immediate restoration prevents the user from losing objects or reaching blocked states, mitigating the intense cognitive frustration and confusion typical of standard commercial video games.

\textbf{Phase 2: Motor Skills and Spatial Reasoning.} Upon unlocking the living room, the user accesses an open space containing chained minigames that combine motor skill rehabilitation with adaptive behavioral training. The sequence progresses logically through environmental care (wrist rotation via an interactive watering can), safe tool handling (manipulating a virtual lighter to train hazardous mechanics with zero real-world risk), body schema exercises (donning a hat to exercise proprioception), and adaptive leisure (calculating 3D trajectories through physics-based dart gun and basketball throwing).

\begin{figure}[htbp]
 \centering
 \includegraphics[width=\columnwidth]{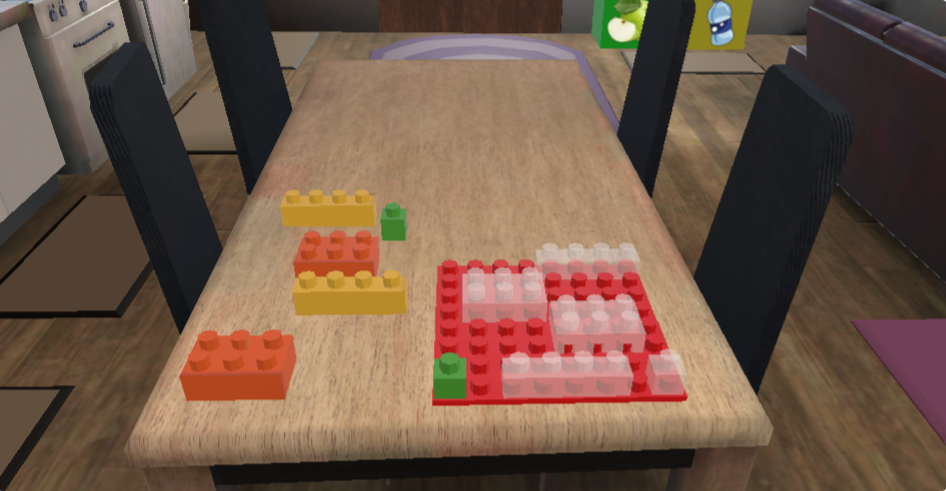}
 \caption{The Lego construction minigame. This interactive module addresses deficits in central coherence and fine motor skills by requiring the user to integrate individual pieces into a global structure.}
 \label{fig:legos}
\end{figure}

A key component of this phase is the \textbf{Lego puzzle} (see \cref{fig:legos}). When the user interacts with a Lego piece, the system renders a translucent ghost indicator at the exact required assembly position. This interactive guide directly supports deficits in contextual processing and central coherence—the ability to see the overall structure from individual parts, which is commonly impaired in ASD \cite{Wang2013}. The system utilizes physical snap-zones that provide immediate haptic and visual validation, encouraging task completion without overwhelming the patient.

\textbf{Phase 3 \& 4: Hygiene and Sequential Processing.} The \textbf{bathroom} phase immerses the user in an aseptic environment dedicated exclusively to hand hygiene. The functional flow is paced by logical constraints. First, the user grabs a solid bar of soap and performs a rubbing motion. 
Second, proximity scripts based on Euclidean distance detect the virtual hands near the faucet, automatically activating the water flow. A background timer ensures the hands remain submerged for the necessary duration before a final success cue is emitted. 

\begin{figure}[htbp]
 \centering
 \includegraphics[width=\columnwidth]{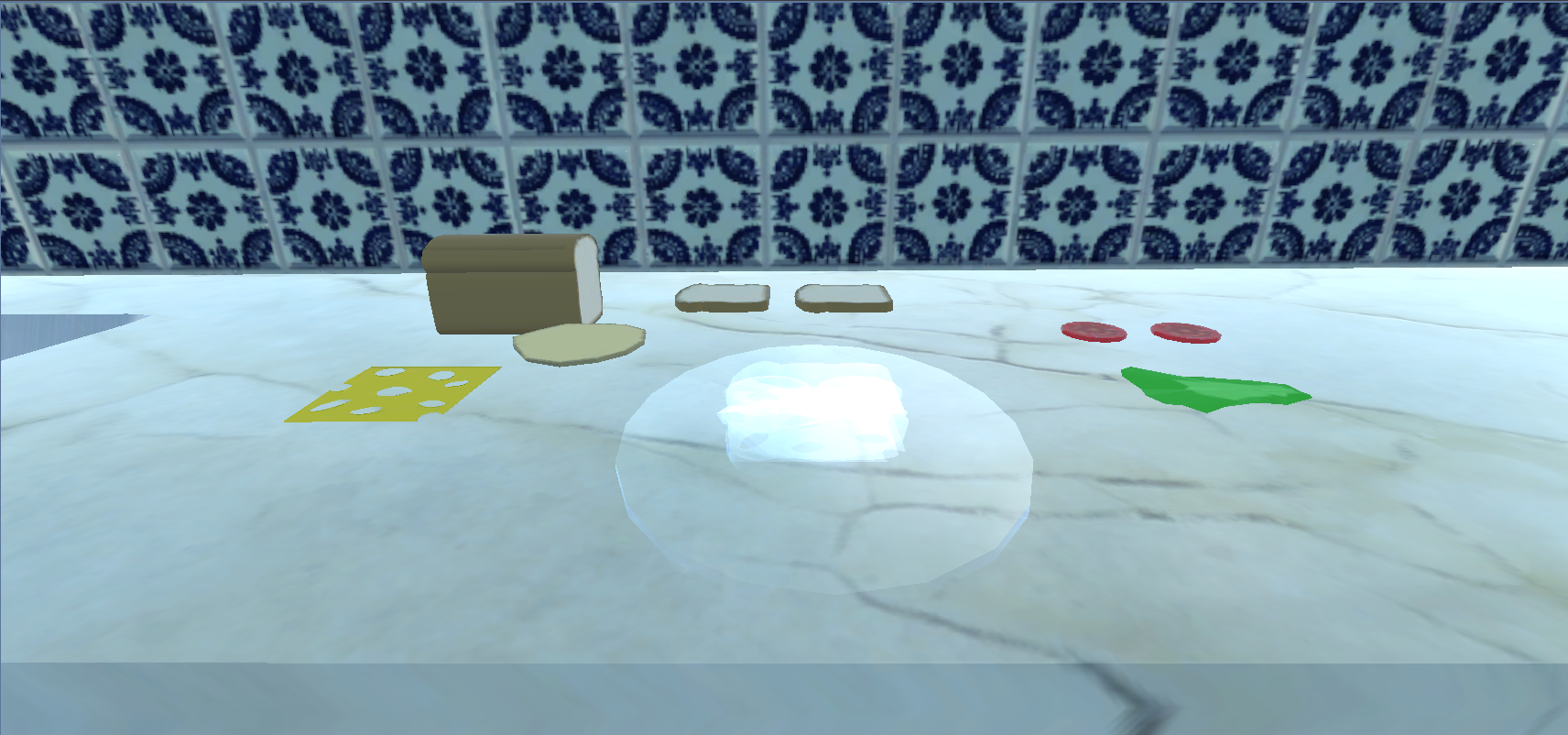}
 \caption{Visual scaffolding in the Kitchen module. Translucent silhouettes prompt the user sequentially, guiding executive functions like planning without saturating the user's attention.}
 \label{fig:sandwich}
\end{figure}

Returning to the living room's integrated \textbf{kitchen}, the final minigame consists of assembling a sandwich on an interactive countertop (see \cref{fig:sandwich}). This activity applies VR-CR principles focused on logical sequencing \cite{Wang2013}. The plate displays the translucent silhouette of the first required ingredient (e.g., a slice of bread). When the user correctly places it, the ingredient snaps into the structure, and the silhouette dynamically updates to show the next item (e.g., tomato, cheese). This visual scaffolding, known clinically as prompting, trains executive functions for step-by-step planning without saturating the child's attention, completing the therapeutic sequence.

\section{Integration of Agentic AI via Visual Perception}
While the procedural minigames described above provide a structured, highly validated environment, deterministic state machines inherently lack flexibility. The system constantly guides the user through predefined paths, but if a child becomes disoriented or displaces an object outside the expected interaction zones, a static program cannot provide specific, contextual help. This lack of adaptability can quickly lead to a therapeutic roadblock.

\subsection{The Spatial Hallucination Problem in XR}
Traditional integration of LLMs in VR relies on passing the static state of the scene via text prompts (e.g., ``The red book is on the bed''). However, spatial computing environments are fully interactive physics simulations. If the user picks up the book and drops it on the floor behind a sofa, the text database becomes instantly obsolete unless every single coordinate is continuously tracked and converted to semantic text: an extremely inefficient process. If the user then asks the AI for help, a standard text-based LLM will hallucinate, insisting the book is still on the bed. This spatial desynchronization damages therapeutic trust and frustrates the neurodivergent child.


\subsection{Exocentric Virtual Camera Pipeline and Optimizations}
To address this critical human-computer interaction challenge, we are enhancing the platform with an Agentic AI driven by a VLM, equipped with visual perception via an Exocentric Virtual Camera Network (see \cref{fig:ai_architecture}). Invisible cameras are strategically distributed throughout the scene, ensuring full coverage of the navigable area. These cameras remain dormant during standard gameplay to conserve GPU resources and maintain the strict 72 fps threshold. Importantly, these cameras solely render the digital 3D environment; they do not record the physical space of the child, completely preserving patient privacy and complying with clinical data regulations.

When a user explicitly asks for help (e.g., ``Where is the red book?'') or the system detects excessive idle time, the agentic perception-action loop activates. {To avoid interrupting beneficial exploration, this idle threshold (initially 90 seconds) dynamically adjusts based on real-time interaction telemetry, error frequency, and the user's spatial proximity to the target, ensuring the AI intervenes only during genuine cognitive blocks.} To ensure seamless operation on standalone mobile hardware, this pipeline incorporates different performance optimizations:

\textit{Dynamic Capture and Downscaling:} The virtual cameras instantly utilize an offscreen render target to capture a 2D frame. To mitigate memory overhead, the frame is downscaled to a 512x512 pixel resolution. 

\textit{Latency Masking:} Network latency during API calls (typically 2-4 seconds) can break immersion and induce anxiety in neurodivergent children. To counteract this, the system instantly triggers a transitional auditory cue (e.g., ``Let me look around the room for you...'') immediately upon query submission, effectively masking the processing delay. 

\textit{Processing and Role Prompting:} The downscaled frame is encoded into Base64 format. The VLM is initialized with a strict system prompt instructing it to assume the role of a supportive pediatric occupational therapist. {Crucially, to mitigate cognitive overload, the prompt enforces syntactic constraints for minimal, direct instructions. Grounded in Socially Assistive Robotics (SAR) principles~\cite{SAR}, this direct responsiveness is more effective for pediatric neurodivergent profiles than simulating complex empathy.} The image and the typed text query are then transmitted via a JSON API payload.

\textit{Contextual Spatial Reasoning:} The AI analyzes the live visual data, entirely bypassing outdated text coordinates. It visually locates the misplaced item in its dynamically altered state. 

\textit{Therapeutic Audio Delivery:} The agent generates an empathetic, highly accurate response (e.g., ``Look down near the sofa, you left the book there.''). This is passed through a Text-to-Speech (TTS) module and delivered via spatial 3D audio using Head-Related Transfer Functions (HRTF), naturally guiding the child's acoustic attention.

\section{Conclusion}
The architecture detailed in this paper demonstrates a clear synergy between spatial computing and AI for neurodevelopmental therapy. The VR application successfully implements Embodied Cognition and gamified ADL training, utilizing low-poly aesthetics, teleportation, and fail-safe error-recovery to mitigate sensory overstimulation. Furthermore, integrating an Agentic AI via a live virtual camera network grants the system visual perception, bypassing the spatial hallucinations inherent in traditional text-based models. This integration bridges the gap between static procedural software and human-like adaptability, offering a resilient, context-aware co-therapist that guides pediatric patients in real time to maximize both therapeutic adherence and patient autonomy.


\section*{Acknowledgements}
This virtual lab is part of UNITE: University Network for Inclusive and digiTal Education, a project funded by the European Union under the Erasmus+ program (Call 2023), Key Action 2: KA220 – Cooperation Partnerships for Higher Education (2023-1-IT02-KA220-HED-000162118).

\bibliographystyle{abbrv-doi}
\bibliography{template}
\end{document}